\documentclass[pre,reprint]{revtex4-2}
\usepackage[utf8]{inputenc}
\usepackage{makecell}
\usepackage{placeins}
\usepackage{amsmath,amsthm,amssymb}
\usepackage{siunitx}
\usepackage{booktabs}
\usepackage{float}
\usepackage{graphicx}
\usepackage{dcolumn}
\usepackage{bm}
\usepackage{color}
\usepackage{hyperref}   
\usepackage[all]{hypcap}
\newcommand{\kbte}{\ensuremath{k_{\mathrm{B}}T_{\mathrm{e}}}}
\newcommand{\silica}{\ensuremath{\mathrm{TF}_{\mathrm{SiO_2}}}}
\newcommand{\sionsilica}{\ensuremath{\mathrm{TF}_{\mathrm{Si+SiO_2}}}}
\newcommand{\micron}{\ensuremath{{\mathrm{\mu m}}}}
\newcommand{\ntsix}{\ensuremath{\mathrm{NT}_{6}}}
\newcommand{\nttwelve}{\ensuremath{\mathrm{NT}_{12}}}
\newcommand{\ntgsix}{\ensuremath{\mathrm{NTG}_{6}}}
\newcommand{\ntgtwelve}{\ensuremath{\mathrm{NTG}_{12}}}
\newcommand{\ntrgsix}{\ensuremath{\mathrm{NTRG}_{6}}}
\newcommand{\ntrgtwelve}{\ensuremath{\mathrm{NTRG}_{12}}}
\DeclareUnicodeCharacter{2212}{-}
\DeclareUnicodeCharacter{202F}{\,}
\draft 

\begin{document}
\title{Heavy-ion acceleration from nanostructures in the enhanced TNSA regime} 
\author{Roopendra Singh Rajawat, Frederic Girard, Samyobrata Mukherjee, Jiyuan Chen}
\affiliation{School of Applied and Engineering Physics, Cornell University, Ithaca, NY-14850, USA}
\author{James King, Sina Anaraki, Shoujun Wang, Ping Zhang, Reed Hollinger}
\affiliation{Department of Electrical and Computer Engineering, Colorado State University, CO-80523, USA}
\author{Jorge Rocca}
\affiliation{Department of Physics, Colorado State University, CO-80523, USA.}
\author{ Gennady Shvets}
\affiliation{School of Applied and Engineering Physics, Cornell University, Ithaca, NY-14850, USA}
\begin{abstract}
A comprehensive experimental study has been performed at the ALEPH laser facility for heavy-ion acceleration from silicon-based nanostructured targets in the target normal sheath acceleration (NEU-TNSA) regime. Periodic rectangular Si pillar arrays and one-dimensional gratings were irradiated by the frequency-doubled $400 \mathrm{nm}$ wavelength laser beam and results are compared with those obtained from flat $\mathrm{SiO_2}$ and Si-on-$\mathrm{SiO_2}$ reference foils. Species-resolved energy spectra of protons, $\mathrm{C^{6+}}$, $\mathrm{O^{6+}}$, $\mathrm{Si^{9+}}$, and $\mathrm{Si^{12+}}$ have been obtained using a Thomson parabola spectrometer coupled to image-plate detectors. The pillar geometry with a $0.6~\mathrm{\mu m}$ trench width produces the highest cutoff energies, reaching 8 MeV for protons and 2.6 MeV per nucleon for $\mathrm{Si^{12+}}$ (74.4 MeV), and generates a $\mathrm{Si^{12+}}$ beam with 50 times the total charge compared to a Si-on-$\mathrm{SiO_2}$ flat-foil. Rotating the gratings by $90^\circ$ in the target plane strongly suppresses the structured-target enhancement, bringing the ion spectra close to or below the flat-foil baseline. This polarization dependence supports the interpretation that direct laser acceleration is the dominant electron-heating mechanism responsible for the enhanced ion acceleration.
\end{abstract}
\maketitle
\section{Introduction}\label{introduction}
Compact ion beams generated by ultrashort-pulse laser-matter interactions have attracted significant interest for radioisotope production in nuclear medicine \citep{Batani_hplse_2025}, injection into conventional accelerator systems \citep{Antici_jap_2008}, ion-driven fast-ignition schemes \citep{Roth_prl_2001,Fernandez_nf_2009}, cancer therapy and radiobiology \citep{Bulanov_pla_2002,Malka_medphys_2004,Tajima_rast_2009, Kraft_njp_2010,Zeil_apb_2013,Aymar_frontphys_2020, Kroll_natphys_2022},  proton radiography of high-energy-density plasmas and implosions \citep{Mackinnon_prl_2006,Li_prl_2008}, and probing the transport and stopping properties of warm dense matter \citep{Malko_natcomm_2022,BaillyGrandvaux_comphys_2025}.

A variety of schemes have been proposed for generating high-charge, high-energy, and well-collimated ion beams. Among the most established mechanisms are radiation pressure acceleration (RPA) \citep{Chen_prl_2009,Wang_prl_2021,Kim_pre_2025} and target normal sheath acceleration (TNSA) \citep{Snavely_prl_2000, Hatchett_pop_2000,Wilks_pop_2001,Ruhl_ppr_2001,Hegelich_prl_2002,Mora_prl_2003,Schreiber_prl_2006,Roth_cern_2016}. However, many advanced acceleration schemes remain challenging to realize experimentally because they require sophisticated target fabrication, stringent laser conditions, and nearly idealized laser profiles to suppress transverse Rayleigh–Taylor-like instabilities \citep{Khudik_pop_2014}. For example, the light-sail regime of RPA requires an ultrahigh-contrast laser pulse with a nearly planar and spatially uniform intensity profile to accelerate the target uniformly and preserve a compact ion bunch. Its performance can also be strongly affected by surface contaminants and target nonuniformities. In contrast, TNSA \citep{Wilks_pop_2001} is widely regarded as a comparatively robust ion-acceleration mechanism, capable of producing high-energy ions with relatively modest constraints on the target geometry and laser profile.

In a TNSA-like mechanism, an ultra-intense laser pulse is incident on the front surface of a thick solid target and generates a cloud of highly energetic electrons. These electrons propagate through the target, escape from the rear surface into vacuum, and induce an intense quasi-static electric field. The resulting field accelerates ions from the rear, non-irradiated surface and generates an intense ion beam. The strength of the accelerating field strongly correlates with the electron temperature $\rm T_e$. In traditional TNSA, $\rm T_e$ is limited by the ponderomotive scaling. Therefore, the generation of a high-flux, high-temperature electron cloud is important for producing an intense ion beam and improving laser-driven ion acceleration. Alternatively,  shaped front surfaces can be employed to control the transverse distribution of the accelerated ions. Nonetheless, it favors mostly lighter ion species \cite{Patel_prl_2003}.

In the past, there have been many suggestions to improve laser-to-target electrons coupling efficiency. Among the most promising is the use of micro- and nanostructured front surfaces to enhance the laser energy absorption. For example, nanowires \citep{Curtis_NC_2018,Vallieres_SR_2021}, nanospheres \citep{Margarone_prl_2012}, nanoholes \citep{Cantono_srep_2021},   micropillars \citep{Jiang_pre_2014,Jiang_PRL_2016, Khaghani_srep_2017}, microtubes \citep{Snyder_pop_2016, Strehlow_srep_2022}, can increase coupling between laser and target electrons.  Of these, nanowire arrays are known to be most efficient to increase the coupling efficiency and are able generate microscale near-critical-density (NCD) plasmas \citep{Curtis_NC_2018}. To preserve nanowires until the main pulse arrives often requires a moderate-intensity laser pulse with very high temporal contrast. At insufficient contrast, the rising edge of the laser pulse can reshape or destroy the nanowires before the peak intensity reaches the target \citep{Dozieres_ppcf_2019,Rocca_optica_2024}.

\begin{figure*} [ht!] \label{fig:Fig1}
\centering
\includegraphics[width=1 \textwidth]{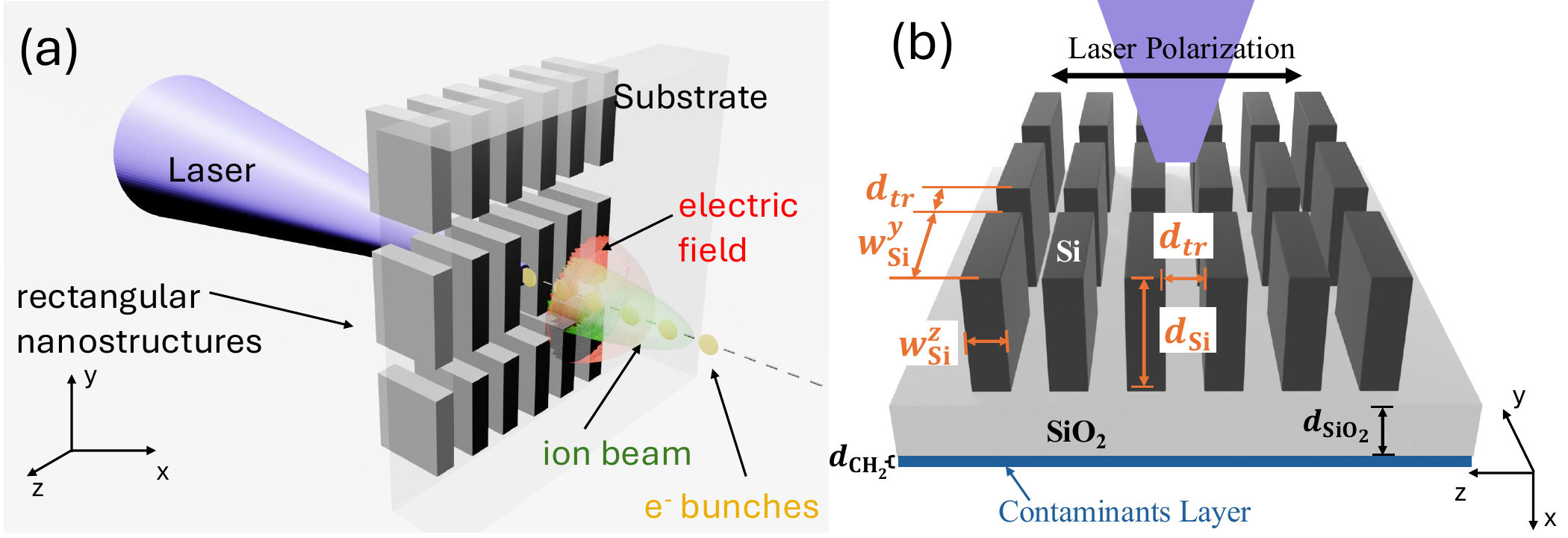}
\caption{(a) Schematic of nanostructure-enhanced heavy-ion acceleration: violet color represents laser pulse, gray color rectangular blocks represent nanostructure target, semitransparent gray block represents substrate, yellow disc represents electron bunches, red hemisphere represents sheath electric field and green hemisphere represents accelerated ion beam. (b) Schematic of the Si rectangular pillars placed on the top of SiO$_2$ substrate and bottom blue color layer represents a CH$_2$ contaminant layer: trench width $d_\mathrm{tr}$, pillar depth $d_\mathrm{Si}$, transverse (parallel) arm length of a pillar $w^y_\mathrm{Si}$ ($w^z_\mathrm{Si}$),  SiO$_2$ substrate depth $d_\mathrm{SiO_2}$, and contaminant layer depth $d_\mathrm{CH_2}$.}
\end{figure*}
 
In this paper, we present and experimentally demonstrate a nanostructure-enhanced ultra-intense target normal sheath acceleration (NEU-TNSA) mechanism. The mechanism is illustrated in Fig.~\ref{fig:Fig1}(a), and a schematic of nanostructured target is shown in Fig.~\ref{fig:Fig1}(b). The target consists of an array of rectangular Si pillars placed on a thin $\mathrm{SiO_2}$ substrate. The gap between the rectangular walls, hereafter referred to as the ``trench,'' serves two purposes: (i) it collects electrons ejected from the target surface, and (ii) it provides a channel for the laser pulse in which these electrons are further accelerated.

The nanostructure considered in this work adapts hybrid features of two commonly used target configurations: a flat solid foil \citep{Wilks_pop_2001} and a nanowire array \citep{Khaghani_srep_2017,Vallieres_SR_2021}. The rectangular Si pillars used here are wider than conventional nanowires, which relaxes the stringent requirements on laser temporal contrast while retaining the ability of the structured front surface to generate a large population of energetic electrons. The geometry also allows the Si structures to be supported by a very thin, mechanically robust substrate, such as silicon oxide SiO$\mathrm{_2}$. The thin substrate maintains the mechanical stability of the target while reducing the transport distance of the energetic electrons before they reach the rear surface.

The NEU-TNSA mechanism operates in two stages. In the first stage, an intense laser pulse is focused at the center of the trench between the two rectangular walls, as shown by the blue laser pulse in Fig.~\ref{fig:Fig1}(a). The oscillating laser electric field extracts the subwavelength attosecond electron bunches \citep{Naumova_PRL_2004} from the ionized Si surfaces into the trench. These electron bunches are then accelerated to relativistic energies via direct laser acceleration (DLA) \citep{Pukhov_pop_1999,Jiang_pre_2014,Arefiev_pop_2016,Khudik_pop_2016} and can reach energies higher than those typically generated from a flat solid-foil target. 

In the second stage, conventional TNSA occurs. A large number of the energetic electrons propagate through the thin substrate and generate an intense quasi-stationary sheath electric field, as illustrated by the red cloud in Fig.~\ref{fig:Fig1}(a). The thin substrate shortens the electron transport distance as well as recirculation timescale, limits the angular spreading, reduces collisional and resistive energy losses \cite{Zhuo_pop_2013, Geng_mre_2020}. These effects help maintain a larger population of energetic electrons at the rear surface, strengthening the sheath field\cite{Mackinnon_prl_2002} that accelerates ions, as indicated by the expanding green cloud in Fig.~\ref{fig:Fig1}(a).

In conventional TNSA, ion acceleration depends strongly on the charge-to-mass ratio, $Z/A$. Ions with larger $Z/A$ respond faster to the sheath field, and protons from the contaminant (see in \ref{fig:Fig1}(b)) layer can move ahead of heavier ions and partially screen them from the strongest accelerating field. As a result, acceleration of heavier ion species is generally less efficient than proton acceleration. To mitigate this limitation, a variety of techniques have been employed, e.g., resistive-heating \cite{Hegelich_prl_2002}, ion-sputtering \cite{Allen_PRL_2004}, laser heating \cite{Offermann_pop_2011} or using a high laser flux \cite{Petrov_pop_2010}. In NEU-TNSA, we will show that the larger flux of energetic electrons generated at the front surface, together with the thin substrate, produces a stronger rear sheath field and may improve heavy-ion acceleration compared with a flat-foil target \citep{Petrov_pop_2010,Nishiuchi_prr_2020}. To the best of our knowledge, this type of efficient heavy-ion acceleration has not been demonstrated for laser-driven trench targets.

The generation of high-flux medium- and heavy-ion beams, including energetic Si and C ions, could be useful for several applications. These include carbon-ion radiation therapy \citep{Ebner_fo_2016}, studies of ion-induced radiation effects in cellular and small-animal models \citep{Kroll_natphys_2022,Bulanov_mp_2008}, nuclear-physics experiments relevant to astrophysical environments, heavy-ion fusion research including inertial fusion energy \citep{Kawata_mre_2016}, and the generation of warm dense matter \citep{Habs_apb_2011,Wang_prx_2021}.

The remainder of the paper is organized as follows. Section \ref{PIC} describes working principles and advantages of NEU-TNSA using 3D particle-in-cell simulations and compares the results with those obtained for a flat-foil. Section \ref{sec:experiment} presents experimental results carried out at ALEPH and section \ref{sec:discussion} discusses them. We summarize our findings in section \ref{sec:summary}.

\section{3D Particle-in-Cell Simulation} \label{PIC}
This section establishes advantages of NEU-TNSA over a TNSA. The target parameters have been optimized using 3D particle-in-cell (PIC) simulations \citep{WarpX} for laser parameters relevant to ALEPH \cite{Wang_OL_2017}. The laser wavelength is $\lambda_{\rm L} = 400~\mathrm{nm}$, with a spot size of $\sigma_{\rm L} ~(\mathrm{FWHM}) = 2~\mu\mathrm{m}$ and a pulse duration of $\tau_{\rm L} (\mathrm{FWHM})= 45~\mathrm{fs}$. The normalized vector potential is $a_{\rm L} = eE_{\rm 0}/(m\omega_{\rm L} c) = 10$, where $e$ is the electron charge, $E_{\rm 0}$ is the peak laser electric field amplitude, $\omega_{\rm L} = 2\pi c/\lambda_{\rm L}$ is the laser frequency, and $c$ is the speed of light. These laser parameters correspond to a pulse energy of approximately $4~\mathrm{J}$ and an on-target intensity of $I_{\rm L} \approx 10^{21}~\mathrm{W/cm^2}$. The laser is propagating in $x-$direction, is polarized along $z$-direction, normal to the pillar walls ($p$-polarized in the $x$-$z$ plane).

\begin{figure}[ht]
\centering
\label{fig:Fig2}
\includegraphics[width=1 \linewidth]{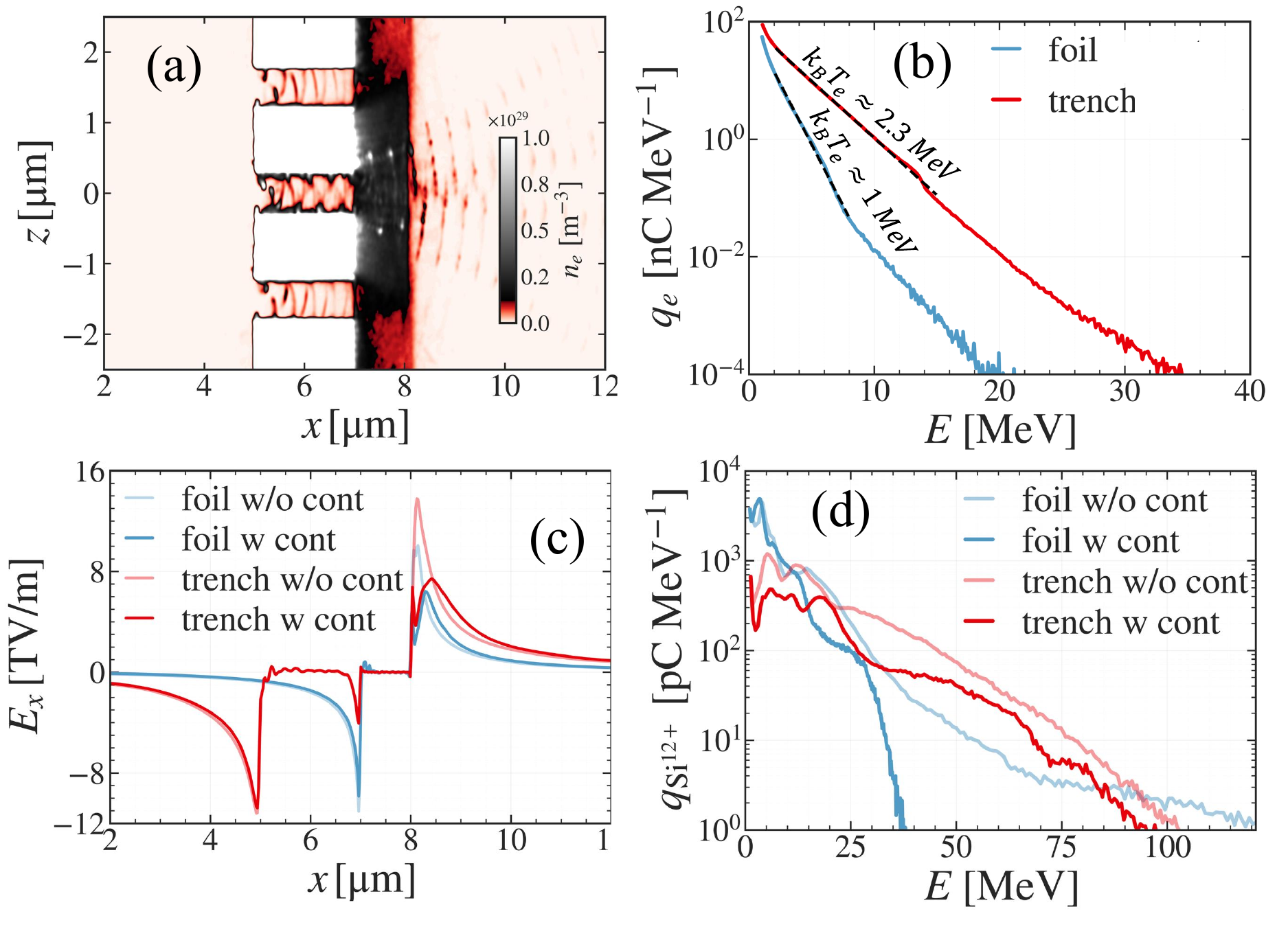}
\caption{Results from 3D PIC simulations for ALEPH laser parameters: $\tau_{\rm L}~(\mathrm{FWHM}) = 45~\mathrm{fs}$, $\lambda_{\rm L} = 400~\mathrm{nm}$, $I_{\rm L} \approx 10^{21}~\mathrm{W/cm^2}$, $P_{\rm L} \approx 80~\mathrm{TW}$, and $E_{\rm L} \approx 4~\mathrm{J}$. The laser peak reaches the target surface at $T = 0~\mathrm{fs}$. (a) Electron-density snapshot at $T \approx -24~\mathrm{fs}$, showing the generation of hot-electron bunches undergoing DLA using a trench target and their propagation through the $1~\mu\mathrm{m}$-thick \silica{} substrate into vacuum. (b) Electron-energy spectra  and (c) transversely averaged sheath electric field at $T \approx 2~\mathrm{fs}$. (d) $\mathrm{Si}^{12+}$ ion spectra at $T \approx 185~\mathrm{fs}$. The dark and light blue lines represent the flat-foil target with and without a contaminant layer, respectively; the dark and light red lines represent the trench target with and without a contaminant layer, respectively. The sheath electric field in panel (c) is averaged over the entire transverse simulation box.}
\end{figure}

For the experimental campaign, targets were fabricated using commercially available Si-on-insulator (SOI) wafers.  The wafer has a $d_{\mathrm{SiO_2}} \approx ~1 \mu\mathrm{m}$ thick $\mathrm{SiO_2}$ substrate, sandwiched between $d_{\mathrm{Si}} \approx 2~\mu\mathrm{m}$ top and 500 \micron{} bottom Si handle layer.  The handle layer was removed (see appendix \ref{app:fabrication} for more details) during fabrication and does not affect ion acceleration. Thus it would not be considered in the simulation studies.  For available laser parameters and for a transverse (to laser polarization) width $w^y_{\mathrm{Si}} = 2.42~\mu\mathrm{m} $, we obtained optimized target with minimum trench width $d_{\rm tr} = 0.6~\mu\mathrm{m}$ and the pillar width as $w^z_{\mathrm{Si}} = 0.9~\mu\mathrm{m} $. The pillar width in transverse direction, $w^y_{\mathrm{Si}} = 2.42~\mu\mathrm{m}$, was chosen based on earlier work from our group \cite{Shcherbakov_nc_2023}, which demonstrated nanoscale trench formation in resonant silicon nanostructures irradiated by mid-infrared laser pulses and attributed the material removal to localized laser-driven explosions. Here for the sake of proof-of-principle studies, we have chosen targets with pre-fabricated trenches. 

The simulation results for the nanostructured targets are compared with a flat $\mathrm{SiO_2}$ foil of thickness $d_{\mathrm{SiO_2}} = 1~\mu\mathrm{m}$, while keeping all laser parameters fixed. To represent the target's realistic condition before laser-target interaction, a $\mathrm{CH_2}$ contaminant layer with thickness $d_{\mathrm{CH_2}} = 20~\mathrm{nm}$ is included at the rear side of the substrate and results are compared with the target in idealized condition without any contaminants. Though a contaminant layer may also be present on the front surface, it is not included in our simulations because the high laser fluence is expected to remove most of it before the laser peak arrives at the target surface. Hereafter, we refer to the rectangular pillars array target with $d_{\rm tr} = 0.6~\mu\mathrm{m}$ trench width as \ntsix{}, and to the bare SiO$_2$ flat-foil target with thickness $d_{\mathrm{SiO_2}} = 1~\mu\mathrm{m}$ as \silica{}.  Additional details of the PIC simulations are provided in the Appendix \ref{app:PIC}

At the early stage of the laser-target interaction, the intense laser electric field ionizes the nanostructure and extracts electrons from the structure walls mainly through Brunel-type \citep{Brunel_prl_1987} and $\mathbf{J}\times\mathbf{B}$ \citep{Kruer_pof_1985} absorption processes, as shown by the electron bunches in Fig.~\ref{fig:Fig2}(a). These electrons are then accelerated inside the trench through DLA \citep{Pukhov_pop_1999,Jiang_pre_2014,Arefiev_pop_2016,Khudik_pop_2016} before reaching the rear substrate. Therefore, a denser and hotter electron population reaches the rear side of the nanostructured target compared with the conventional flat-foil target, as shown in Fig.~\ref{fig:Fig2}(b).

For the flat-foil target, electrons are heated mainly by the oscillating ponderomotive force of the laser. However, due  to the very steep laser-target interaction boundary, the electrons do not reach the ponderomotive temperature and attain $k_B T_e \approx 1.~\mathrm{MeV}$ (see dark blue line in \ref{fig:Fig2}(b)). This temperature is closer to the Haines scaling \citep{Haines_prl_2009}, $\kbte = m_e c^2(\sqrt{1+\sqrt{2}a_0}-1) \approx 1.5~\mathrm{MeV}$, which is formulated for steep or sharp laser-target interaction boundaries. Thus this electron temperature may be attributed to a very sharp target boundary and tightly focused laser spot \cite{Dover_prl_2020}. A carefully engineered laser pre-pulse may overcome this restriction on electron temperature by creating a pre-plasma (smooth boundary)\cite{Kaluza_prl_2004}. This is beyond the scope of this article and may be explored in the future investigations using the fundamental wavelength ($\lambda_{\rm L} = 800$ nm) of a Ti:Sa laser.

In contrast, the hot-electron temperature for the electrons generated by the nanostructured target reaches $\kbte \approx 2.3~\mathrm{MeV}$ (see dark red line in \ref{fig:Fig2}(b)), which is closer to the ponderomotive scaling, $\kbte^{\mathrm{Pond}} = m_e c^2(\sqrt{1+a_0^2/2}-1) \approx 3.1~\mathrm{MeV}$ \citep{Wilks_prl_1992}. The electron spectrum also extends into a superponderomotive tail with a cutoff energy of approximately $E \approx 13~\kbte^{\mathrm{Pond}}$. We found that a wider trench, e.g., $d_{\rm tr} = 1.2$ \micron{}, can produce hotter electron population, however, it results in comparable acceleration of heavy ion species (not shown here).

The denser and hotter population of energetic electrons produced by a \ntsix{} target results in a stronger rear-surface sheath electric field, as shown in Fig.~\ref{fig:Fig2}(c) by dark red line compared to that obtained using a flat-foil target and shown by the dark blue line in Fig.~\ref{fig:Fig2}(c). Consequently stronger sheath field results into extreme ionization of bulk and stronger ion acceleration from the rear surface of the target. 

The target consists of multiple ion species along with a contaminant on the rear surface of the substrate. Therefore, several ion species with different charge-to-mass ratios ($Z/A$) can be accelerated simultaneously. Although thin layer of contaminants do not significantly change the electron energy spectra (not shown here),  though, the lighter ions species such as proton and carbon, present in the contaminant layer, can play a critical role by screening heavier ions from the accelerating field. Once the rear-surface sheath field is established (see light red and blue lines in \ref{fig:Fig2}(c) for , respectively), the lighter ions present in the contaminant layer accelerate first from the strongest sheath field \citep{Petrov_pop_2010} and move ahead of the heavier ions. This screening reduces the electric field experienced by the heavier ions (see dark red and blue lines compare to light red and blue lines in \ref{fig:Fig2}(c)), and prevents them from interacting with the strongest part of the sheath field. As discussed earlier and shown in \ref{fig:Fig2}(b), NEU-TNSA generates a much larger flux of fast electrons than a \silica{}. This enhanced electron flux can therefore deplete the contaminant layer more effectively, allowing the heavier ions to experience a stronger sheath field and accelerating them more efficiently compared to the flat-foil target.

For the available laser intensity and the subsequently generated sheath-field strength, $\mathrm{Si}^{12+}$, with $Z/A \approx 0.43$, is the highest Si charge state that is efficiently accelerated in our simulations. Though, $\mathrm{Si}^{14+}$ ions with $Z/A = 0.5$ are also generated, they appear at a very late stage of the interaction and only a small number of these ions are accelerated to high energy. Most of $\mathrm{Si}^{14+}$ ions are generated from the pillars, and due to their large radial divergence, most of them would not be captured by the detector, which is why we do not take ions originating from pillars into account for calculating the ion spectra. Thus $\mathrm{Si}^{12+}$ \citep{McGuffey_njp_2016,Zhanna_prx_2019} is the charge state accelerated most efficiently in our scheme. Figure~\ref{fig:Fig2}(d) shows the energy spectrum of $\mathrm{Si}^{12+}$ ions for both ideal (w/o contaminants) and real target conditions, where the stronger rear-surface sheath field generated by the \ntsix{} target (see dark red line) produces a higher-flux heavy-ion beam than the conventional \silica{} target (see dark blue line). The total number of energetic ions is also increased, indicating an enhanced laser-to-ion energy conversion. The presence of contaminants affects ion spectra accelerated from a flat-foil target more than \ntsix{}, because the electron flux generated by the latter target is hotter and longer-lived compared to the former target. Without the contaminants, $\mathrm{Si}^{12+}$ cut-off for a flat-foil reaches $E_{\mathrm{cut}}\approx$ 130 MeV, and with contaminants it is restricted to only $E_{\mathrm{cut}}\approx$ 35 MeV. In contrast, for a \ntsix{} target, even though an idealized target produces overall more accelerated ion yield, cutoff energies for both target conditions are closer to each other $E_{\mathrm{cut}} \approx 100$ MeV, which demonstrates a clear advantage of using a \ntsix{} target over a flat-foil target. 

In addition to the sheath electric field formed at the rear surface, a comparatively stronger sheath field is also generated at the front surface of the target, as shown in Fig.~\ref{fig:Fig2}(c). This front-side sheath field develops due to the accumulation of a population of fast, thermally distributed electrons near the laser-irradiated surface, which produces a strong charge-separation field. As a result, ions located at the front surface are accelerated in the direction opposite to the laser propagation, producing a backward-directed ion population \citep{Curtis_prr_2021}.  The NT$_{\mathrm{6}}$ produces stronger front sheath electric field, which may support more efficient ion acceleration than a TF$_\mathrm{SiO_2}$ target.

\section{Experimental Results} \label{sec:experiment}
\begin{figure}[tbp!]
\centering
\includegraphics[width=1 \linewidth]{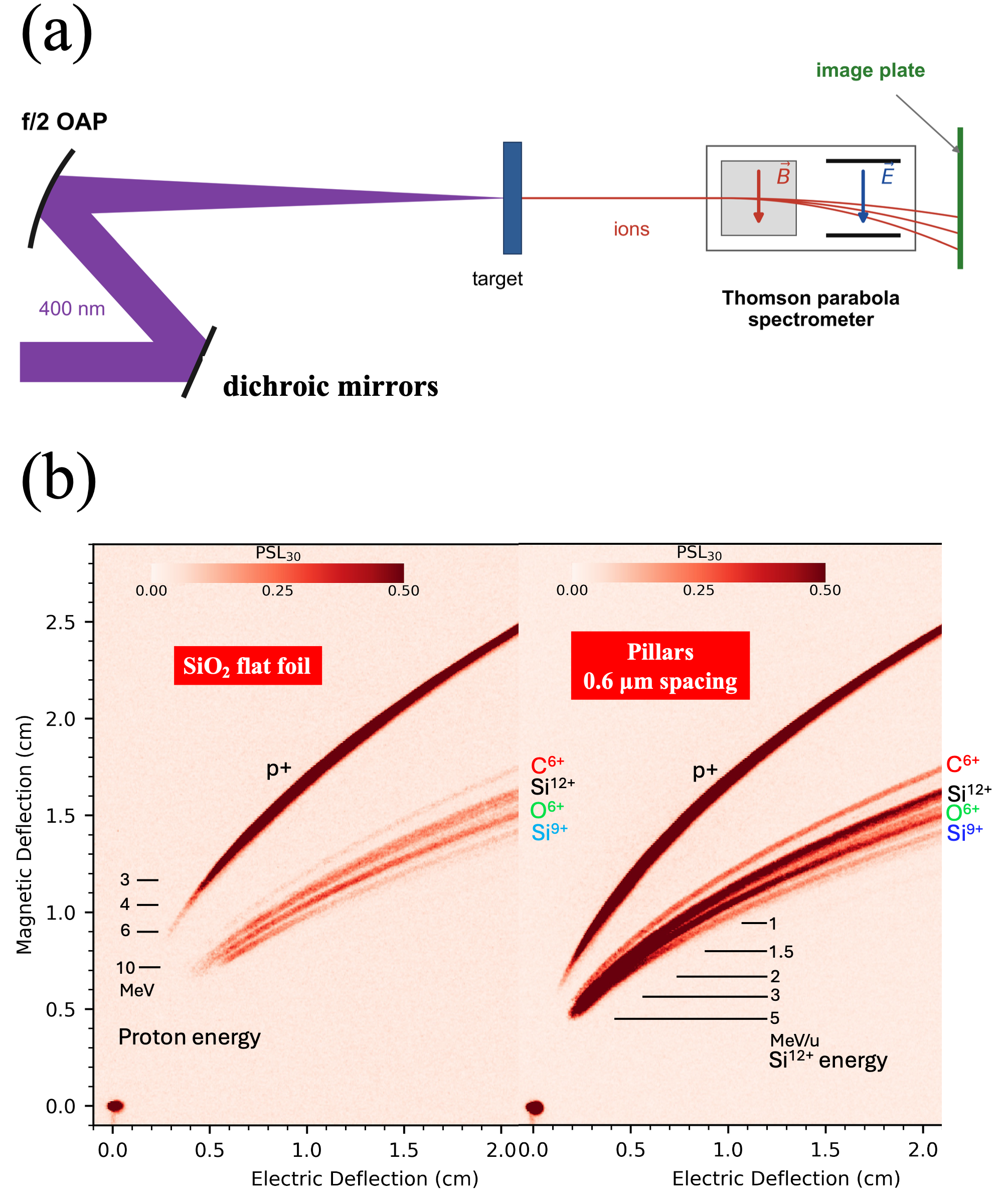}
\caption{(a) Schematic of experimental setup: a frequency-doubled $\lambda_{\rm L} =$ 400 nm laser beam is focused using f/2 optics on the target and accelerated charge is collected using on-axis Thomson parabola spectrometer.  (b) Thomson Parabola Spectrometer measurements comparing ion emission from $\mathrm{SiO_2}$ flat‑foil (left) and $\mathrm{0.6 \mu m}$‑trench pillar targets (right). The deflection maps show proton and heavy‑ion (Si, O, C) traces, with corresponding energy scales indicated in MeV for protons and MeV per nucleon for the heavy‑ion species. The pillar geometry produces markedly stronger signals and a pronounced enhancement of low‑energy $\mathrm{O^{6+}}$ and $\mathrm{Si^{12+}}$ ions relative to the flat-foil.  \label{fig:TPS} }
\end{figure}

The experiments were performed using Colorado State University’s ALEPH petawatt-class titanium sapphire (Ti:Sa) laser \cite{Wang_OL_2017}. The experimental setup is shown in Fig \ref{fig:TPS}(a). A laser beam with a central wavelength of 400 nm, obtained by frequency doubling the fundamental 800 nm beam of a Ti:Sa laser system interacts with a solid target consisting of a Si rectangular pillars array kept on a thin air-bridged $\mathrm{SiO_2}$ membrane and generates ion beams that are accelerated mostly along the target-normal direction from the rear side of the target. The ions are detected using a Thomson Parabola Spectrometer (TPS) \citep{Nedbailo_RSI_2023}. The target alignment and details of the experimental setup are discussed in appendix \ref{app:aleph_laser} . 

A comparison of raw images of TPS measurements between \silica{} and \ntsix{} is shown in left and right part of Fig. \ref{fig:TPS}(b), respectively. Fig. \ref{fig:TPS}(b) clearly reveals that the relative brightness for spatially separated parabolic traces for a \ntsix{} target is substantially higher in protons as well as in heavy-ion yields compare to \silica. These traces, from bottom to top, are identified as $\mathrm{Si^{9+}}$, $\mathrm{O^{6+}}$, $\mathrm{Si^{12+}}$, $\mathrm{C^{6+}}$ and protons $p^+$. The peak yield for different identified traces are summarized in table \ref{tab:compareNT6vsflatfoil} and denotes the maximum value of its spectrum, irrespective of the energy at which the maximum occurs. The \ntsix{} produces an order of yield enhancement relative to the \silica{} ranging from $\sim 2\times$ for protons to $\sim 27\times$ for $\mathrm{C^{6+}}$, with the heavier ions ($\mathrm{O^{6+}}$, $\mathrm{Si^{9+}}$, and $\mathrm{Si^{12+}}$) enhanced by factors of $3$-$9$. 

The relatively small increase in the ionization potential from $\mathrm{Si}^{9+}$ to $\mathrm{Si}^{12+}$, allows the bulk silicon ions to reach the $\mathrm{Si}^{12+}$ state, whereas the large step in ionization potential between $\mathrm{Si}^{12+}$ and $\mathrm{Si}^{13+}$, associated with the closed-shell $1s^2$ configuration of $\mathrm{Si}^{12+}$, prevents further ionization \cite{McGuffey_njp_2016}. The lack of detection of $\mathrm{O}^{7+}$ also suggests that the rear-sheath field may not have reached a sufficiently high amplitude to ionize a significant fraction of bulk $\mathrm{Si}^{12+}$ ions to $\mathrm{Si}^{13+}$.

\begin{table}[h!] \label{tab:compareNT6vsflatfoil}
\caption{A comparison of peak yield between \ntsix{} and \silica{} targets. The peak yield denotes the maximum value of its spectrum, irrespective of the energy at which the maximum occurs.}
\centering
\begin{tabular}{lccc}
\hline
Species & Peak yield  & Peak yield  & Enhancement \\
\hline
& (Pillars $0.6$) & ($\mathrm{SiO_2}$ flat) & \\
& $\mathrm{\times 10^8}$ & $\mathrm{\times 10^8}$  \\
\hline
${\bf \mathrm{O^{6+}}}$    & 1.1 	& 0.18 & $6.0\times$  \\
${\bf \mathrm{Si^{9+}}}$   & 0.35 	& 0.11 & $3.4\times$  \\
${\bf \mathrm{Si^{12+}}}$  &  1.4 	& 0.16 & $8.5\times$  \\
\hline
\end{tabular}
\end{table}

The enhanced proton and heavy-ion signals from the \ntsix{} target are consistent with the larger hot-electron population and stronger rear-surface sheath field found in the simulations. The simulations also suggest that heavy-ion acceleration from the structured target is less sensitive to contaminant screening than that from the flat foil. We discuss this interpretation further in Section \ref{sec:discussion}D. 

\subsection{Dependence of NEU-TNSA on Target Geometry} \label{sec:additional}
This section extends the comparison of the nanostructured targets by considering variations in trench width, $d_{\rm tr}$, Si structure width, $w_{\mathrm{Si}}$, material composition and orientation relative to the laser polarization. These target configurations have been employed during the same experimental campaign to examine the dependence of ion acceleration on the target geometry and to better understand the underlying acceleration mechanism. In particular, the polarization-rotation control provides a way to distinguish the role of the target orientation relative to the laser electric field.

\begin{figure}
\label{fig:ion spectra}
\centering
\includegraphics[width=1 \linewidth]{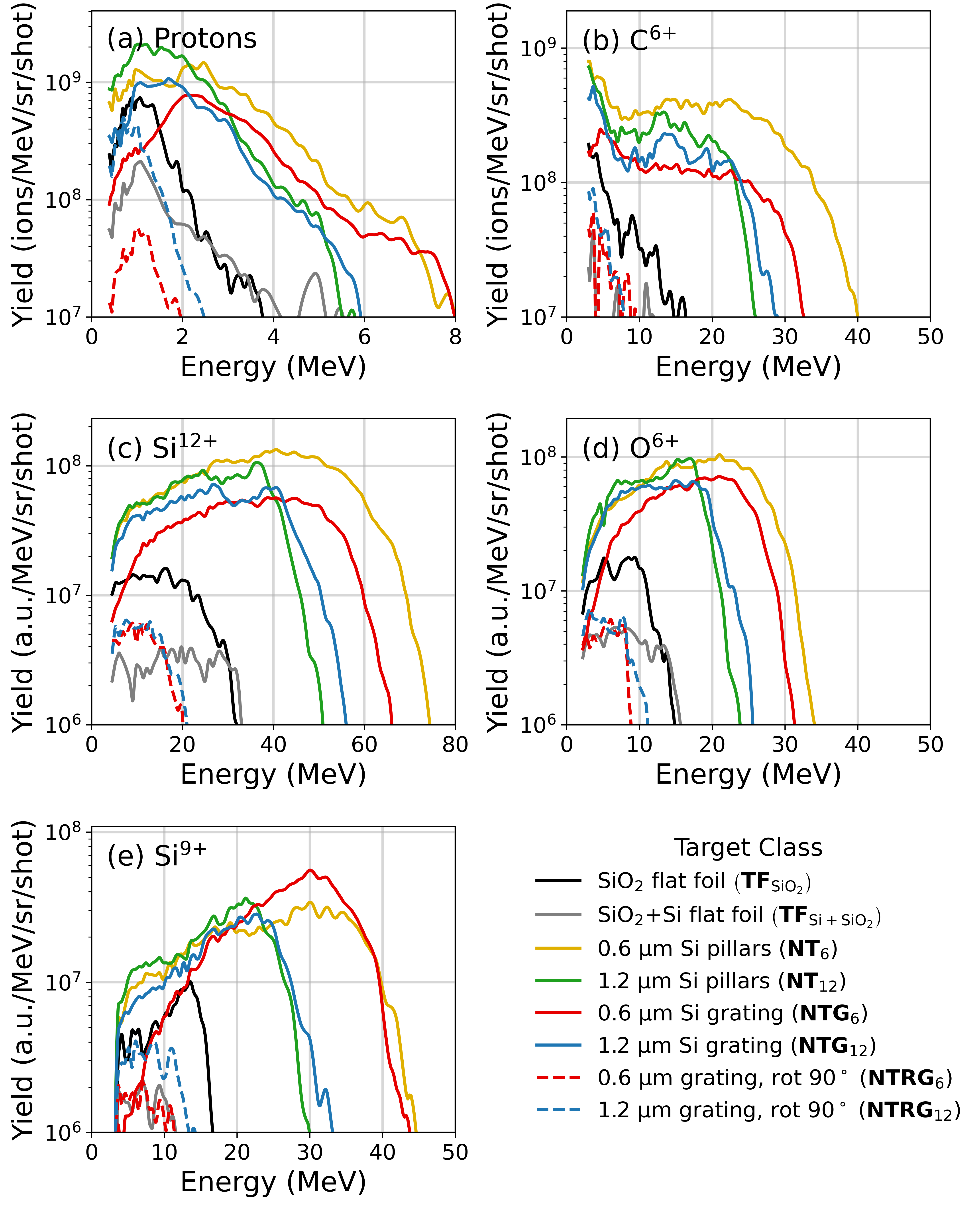}
\caption{Species-resolved energy spectra for the eight target classes: (a) protons, (b) $\mathrm{C}^{6+}$, (c) $\mathrm{Si}^{12+}$, (d) $\mathrm{O}^{6+}$, and (e) $\mathrm{Si}^{9+}$. The curves correspond to the bare $\mathrm{SiO_2}$ flat foil (TF$_{\mathrm{SiO_2}}$; black solid); the Si-on-$\mathrm{SiO_2}$ flat foil (TF$_{\mathrm{Si+SiO_2}}$; gray solid); the $0.6~\mu\mathrm{m}$ (\ntsix{}; gold solid) and $1.2~\mu\mathrm{m}$ Si pillar (\nttwelve{}; green solid) targets,  and ; the corresponding one-dimensional Si gratings, NTG$_6$ (solid red) and NTG$_{12}$ (solid blue); and the same gratings rotated by $90^\circ$ in the target plane, NTRG$_6$ (dashed red) and NTRG$_{12}$ (dashed blue). Each spectrum is averaged over multiple shots.}  
\end{figure}

Table~\ref{table:Target} contains all 8 kind of targets, their names,  target parameters and material compositions: in addition to the Flat foil (TF$_\mathrm{SiO_2}$) and the Pillars (\ntsix) target shown in Fig.~\ref{fig:TPS}, the campaign included \nttwelve{} (pillars with $d_{\rm tr} = 1.2~\mu\mathrm{m}$), one-dimensional micro-trench gratings (NTG) with parameters $d_{\rm tr} = 0.6~\mu\mathrm{m}; w_\mathrm{Si} = 100~\mathrm{\mu m}$ (hereinafter referred as NTG$_{6}$), $d_{\rm tr} = 1.2~\mu\mathrm{m}; w_\mathrm{Si} = 100~\mathrm{\mu m}$ (hereinafter referred as NTG$_{12}$), and the same gratings rotated by $90^\circ$, i.e., trench rotated grating (NTRG), hereinafter referred as NTRG$_{6}$ and NTRG$_{12}$, respectively. For the unrotated gratings, the long axis is perpendicular to the laser polarization, whereas for the rotated gratings it is parallel to the polarization direction. A flat foil with material composition $\mathrm{SiO_2 + Si}$ (hereinafter referred as \sionsilica{}) is also included to separate the effect of the Si layer from that obtained of the TF$_\mathrm{SiO_2}$ target. 

\begin{table}[h!]
\caption{Geometrical parameters of fabricated targets and used in the experiment.  The parameters are defined as: trench width $d_\mathrm{tr}$, and the  transverse ($w^y_\mathrm{Si}$) and parallel ($w^z_\mathrm{Si})$ arm lengths of a pillar, defined as parallel and transverse to laser polarization.}
\label{table:Target}
\centering
\begin{tabular}{lcccc}
\hline
Pattern & Material & $d_{\rm tr} (\mathrm{\mu m})$  & $w^y_\mathrm{Si} (\mathrm{\mu m})$ & $w^z_\mathrm{Si} (\mathrm{\mu m})$\\
\hline
Pillars (\ntsix)       									& Si on SiO$_2$ & 0.6  & 2.4 & 0.9  \\
Pillars (\nttwelve)     								& Si on SiO$_2$& 1.2  & 2.4  & 0.6 \\
Grating (NTG$_{6}$)       						& Si on SiO$_2$ & 0.6  & 100 & 0.9 \\
Grating (NTG$_{12}$)     							& Si on SiO$_2$ & 1.2  & 100  & 0.6\\
\makecell{Rotated Grating \\ (NTRG$_{6}$)}      			& Si on SiO$_2$ & 0.6  & 100  & 0.9 \\
\makecell{Rotated Grating \\ (NTRG$_{12}$)}  		& Si on SiO$_2$ & 1.2  & 100  & 0.6\\
Flat foil (TF$_\mathrm{SiO_2}$)     		& SiO$_2$ 			& --  & 100  & --\\
Flat foil (TF$_{\mathrm{Si+SiO_2}}$)      & Si on SiO$_2$ & --  & 100  & --\\
\hline
\end{tabular}
\end{table}

Figure~\ref{fig:ion spectra} presents the species-resolved ion spectra obtained from all eight target classes. The lineout-based extraction procedure described in the Appendix \ref{app:data} has been employed for all target configurations, allowing a direct comparison of the ion spectra and the effects of trench width, target geometry, material composition, and polarization orientation. The cut-off energies for identified ion traces are summarized in table \ref{tab:cutoff_energies} and their total integrated ion yield is summarized in table \ref{tab:integrated_flux}.  The trace data signals were integrated over energies between the lower and the higher cutoffs. Even though every signal represents PSL30 values, for an image-plate BAS-TR, the calibration from PSL30 to real ion count scaling exist only for protons \cite{Martin_RSI_2022} and carbon \cite{Doria_rsi_2015} ions. Thus protons and carbon are plotted in ions/MeV/sr/shot units and other heavy ion species are plotted in PSL30/MeV/sr/shot units. Below, we compare cutoff energies, highest yield and total integrated yield for different species.

\begin{table}[t]
\centering
\caption{Ion cutoff energies at yield limits of $10^{7}$ ions/MeV/sr/shot for protons and carbons and $10^{6}$~ PSL30/MeV/sr/shot for other heavy ion species. }
\label{tab:cutoff_energies}
\renewcommand{\arraystretch}{1.15}
\resizebox{\columnwidth}{!}{%
\begin{tabular}{lccccc}
\toprule
& \multicolumn{5}{c}{Cutoff energy, $E_{\mathrm{cut}}$ [MeV]}\\
\cmidrule(lr){2-6}
Target & (a) Protons & (b) C$^{6+}$ & (c) Si$^{12+}$ & (d) O$^{6+}$ & (e) Si$^{9+}$ \\
\midrule
$\mathbf{TF}_{\mathrm{SiO_2}}$    		& 3.8	& 16.4	& 31.9 & 14.8 & 16.7 \\
$\mathbf{TF}_{\mathrm{Si+SiO_2}}$ 	& 5.5 	& 11.9	& 33.0 & 15.6 & 11.5\\
$\mathbf{NT}_{6}$                 					& 8  		& 40.	& 74.4 & 34.1 & 44.6\\
$\mathbf{NT}_{12}$                					& 5.8 	& 28.0	& 50.9 & 23.8 & 29.9\\
$\mathbf{NTG}_{6}$                					& 8  		& 32.6	& 66.0 & 31.3 & 43.8\\
$\mathbf{NTG}_{12}$               				& 5.9 	& 29.	& 56.0 & 25.6 & 33.1\\
$\mathbf{NTRG}_{6}$               				& 2.0 	& 9.6	& 20.1 & 8.8  & 11.4\\
$\mathbf{NTRG}_{12}$              				& 2.5 	& 8.0	& 21.0 & 11.1 & 14.2\\
\bottomrule
\end{tabular}}
\end{table}

\textit{protons}: The \ntsix{} and \ntgsix{} targets reach the highest proton cutoff energy, approximately $8~\mathrm{MeV}$, as shown by the solid yellow and red lines in Fig.~\ref{fig:ion spectra}(a), respectively. This is roughly twice the cutoff energy of the bare \silica{} foil and approximately 1.3 times those of \nttwelve{} and \ntgtwelve{}. At approximately $1~\mathrm{MeV}$, the proton yield from \ntsix{} is comparable to that from \silica{} and about three times that from \sionsilica{}. The energy-integrated proton yields from \ntsix{} and \nttwelve{} are comparable, approximately twice those from the unrotated gratings, \ntgsix{} and \ntgtwelve{}, and approximately 10 and 40 times those from the rotated gratings, \ntrgtwelve{} and \ntrgsix{}, respectively. The integrated yield from \ntsix{} is approximately five times that from \silica{}. Thus, \ntsix{} combines the highest proton cutoff energy with an energy-integrated yield comparable to that from \nttwelve{}.

\textit{${ \mathrm{C}^{6+}}$}: The $\mathrm{C}^{6+}$ spectra are shown in Fig.~\ref{fig:ion spectra}(b). The \ntsix{} target (solid yellow line) reaches the highest cutoff energy, $E_{\mathrm{cut}} \approx 40~\mathrm{MeV}$ ($3.4~\mathrm{MeV}$ per nucleon), and produces the highest energy-integrated yield. The \ntgsix{} target follows with $E_{\mathrm{cut}} = 32.6~\mathrm{MeV}$. The remaining cutoff energies are approximately $29~\mathrm{MeV}$ for the targets identified below and range from approximately $8$ to $16~\mathrm{MeV}$ for \ntrgtwelve{}, \ntrgsix{}, \sionsilica{}, and \silica{}. The unrotated gratings reach higher cutoff energies than either flat foil, while the rotated-grating spectra are comparable to the \sionsilica{} reference. The energy-integrated yield from \ntsix{} is approximately twice that from \nttwelve{} and approximately 100 times that from \sionsilica{}.

\textit{${ \mathrm{Si}^{12+}}$}: Silicon is the heaviest element detected in the experiment, and the $\mathrm{Si}^{12+}$ spectra are shown in Fig.~\ref{fig:ion spectra}(c). The \ntsix{} target gives the highest yield across the measured energy range and reaches the highest cutoff energy, $E_{\mathrm{cut}} = 74.4~\mathrm{MeV}$ ($2.7~\mathrm{MeV}$ per nucleon), as shown by the yellow curve. The \ntgsix{} target gives the next-highest cutoff energy, approximately $66~\mathrm{MeV}$, followed by \ntgtwelve{} and \nttwelve{}, with cutoff energies of approximately $56$ and $51~\mathrm{MeV}$, respectively. The two flat foils reach similar cutoff energies of approximately $33~\mathrm{MeV}$, while both rotated gratings reach approximately $21~\mathrm{MeV}$. The energy-integrated yield from \ntsix{} is approximately twice that from \nttwelve{} and 2.4 times those from \ntgsix{} and \ntgtwelve{}. It is also approximately 18 times that from \silica{} and approximately 50 times those from \sionsilica{} and the two rotated gratings. 

${\mathrm{O}^{6+}}$: The traces are presented in Fig.~\ref{fig:ion spectra}(d). The \ntsix{} target reaches the highest cutoff energy, $E_{\mathrm{cut}} = 34.1~\mathrm{MeV}$ ($2.13~\mathrm{MeV}$ per nucleon), followed by \ntgsix{} ($31.3~\mathrm{MeV}$), \ntgtwelve{} ($25.6~\mathrm{MeV}$), and \nttwelve{} ($23.8~\mathrm{MeV}$). The two flat-foil targets reach comparable cutoff energies of approximately $15~\mathrm{MeV}$, while the rotated gratings give the lowest cutoff energies, ranging from approximately $9$ to $11~\mathrm{MeV}$. At low energies, the yields from \ntsix{}, \nttwelve{}, and \ntgtwelve{} are comparable, followed by those from \ntgsix{} and \silica{}. The yield from \sionsilica{} is comparable to those from the rotated gratings. The energy-integrated yield from \ntsix{} is approximately 1.7 times that from \nttwelve{}, 1.6 times that from \ntgsix{}, and 1.9 times that from \ntgtwelve{}. It is approximately 13 times that from \silica{}, 33 times that from \sionsilica{}, and 40-56 times those from the rotated gratings. Thus, \ntsix{} gives both the highest oxygen cutoff energy and the highest energy-integrated yield.

$\mathbf{\mathrm{Si}^{9+}}$: The traces are presented in Fig.~\ref{fig:ion spectra}(e). The \ntsix{} and \ntgsix{} targets reach similar cutoff energies of $E_{\mathrm{cut}} = 44~\mathrm{MeV}$. All nanostructure targets produce comparable yields up to approximately $25~\mathrm{MeV}$. The targets with a trench width of $1.2~\mu\mathrm{m}$ reach lower cutoff energies: $33~\mathrm{MeV}$ for \ntgtwelve{} and $29.9~\mathrm{MeV}$ for \nttwelve{}. The \silica{} and \sionsilica{} flat foils reach cutoff energies of $16.7~\mathrm{MeV}$ and $11.5~\mathrm{MeV}$, respectively, while the rotated gratings reach approximately $11$-$14~\mathrm{MeV}$. The highest energy-integrated yield is obtained from \ntgsix{}, approximately 17\% higher than that from \ntsix{}, followed by \nttwelve{} and \ntgtwelve{}. The energy-integrated yield from \ntsix{} is approximately 1.6 times that from \nttwelve{}, 1.9 times that from \ntgtwelve{}, 10 times that from \silica{}, and 33 times that from \sionsilica{}. The rotated gratings give the lowest integrated yields, approximately 23-45 times lower than that from \ntsix{}. No intermediate silicon charge states between $\mathrm{Si}^{9+}$ and $\mathrm{Si}^{12+}$ were resolved in the measured spectra. 

\begin{table}[t]
\centering
\caption{Energy-integrated yields in $10^8$ PSL30/sr/shot units.}
\label{tab:integrated_flux}
\renewcommand{\arraystretch}{1}
\begin{tabular}{lccccc}
\toprule
Target & (a) Si$^{12+}$ & (b) O$^{6+}$ & (c) Si$^{9+}$ \\
\midrule
$\mathbf{TF}_{\mathrm{SiO_2}}$    		& \num{2.9}  & \num{1.5} 	& \num{0.78}\\
$\mathbf{TF}_{\mathrm{Si+SiO_2}}$ 	& \num{0.92} & \num{0.58} 	& \num{0.23}\\
$\mathbf{NT}_{6}$                 					& \num{53.0} & \num{19.0} 	& \num{7.7}\\
$\mathbf{NT}_{12}$                					& \num{27.0} & \num{11.0} 	& \num{4.7}\\
$\mathbf{NTG}_{6}$                					& \num{22.0} & \num{12.0} 	& \num{9.0}\\
$\mathbf{NTG}_{12}$              					& \num{22.0} & \num{9.9} 	& \num{4.1}\\
$\mathbf{NTRG}_{6}$               				& \num{0.73} & \num{0.34} 	& \num{0.17}\\
$\mathbf{NTRG}_{12}$              				& \num{0.82} & \num{0.47} 	& \num{0.34}\\
\bottomrule
\end{tabular}
\end{table}

\section{Discussion} \label{sec:discussion}

\subsection{Geometry-dependent enhancement and the NT$_\mathrm{6}$ optimum}
The principal experimental results of this campaign are the systematic enhancement of both proton and heavy-ion yields produced by the NT$_\mathrm{6}$ targets relative to the NT$_\mathrm{12}$ pillars and both flat-foil references, namely, bare TF$_\mathrm{SiO_2}$ and TF$_{\mathrm{Si+SiO_2}}$. The enhancements are observed for every detected species, including protons, $\mathrm{C^{6+}}$, $\mathrm{O^{6+}}$, $\mathrm{Si^{9+}}$, and $\mathrm{Si^{12+}}$, but it is strongly species-dependent. The proton enhancement is modest (Figure\ref{fig:ion spectra} (a)), while the heavier ions exhibit substantial enhancement of energy-integrated yields and clear extensions of their cutoff energies, with $\mathrm{C^{6+}}$ showing the largest relative gains followed by $\mathrm{Si^{12+}}$. In the traditional TNSA, the maximum ion energy scales linearly with the ion charge state, $Z$, and only logarithmically with the rear-side acceleration time \cite{Mora_prl_2003,Schreiber_prl_2006}, where time is strongly ion plasma frequency dependent. Therefore, a uniform increase in the hot-electron temperature, $T_e$, preferentially benefits ions with low $Z/A$ compare to protons. The species hierarchy observed in Figure~\ref{fig:ion spectra} is therefore consistent with a sheath field that is both stronger and longer-lived than that produced by the flat reference foils.

The laser focal spot at best focus, $\sigma_{\rm L} \approx 2.3~\mathrm{\mu m}\times1.1~\mathrm{\mu m}$, is comparable to the unit cell of either structured geometry, and the pointing jitter of approximately $2~\mathrm{\mu m}$ is also comparable to the unit-cell dimensions. On any individual shot, the laser therefore illuminates approximately one trench-plus-pillar unit at a lateral offset that varies randomly within the array. The spectra in Fig. \ref{fig:ion spectra} are averaged over multiple shots to reduce variability associated with pointing and other shot-dependent conditions (see details in appendix \ref{app:ip_calibration}). Despite this averaging, the \ntsix{} geometry consistently outperforms the \nttwelve{} geometry across all species.

The grating data place the pillar comparison within a broader geometric context. At both $0.6~\mathrm{\mu m}$ and $1.2~\mathrm{\mu m}$ trench widths, the \ntgsix{} and \ntgtwelve{} generally produce heavy-ion yields below those of the corresponding \ntsix{} and \nttwelve{}, respectively. The exceptions are: \ntgtwelve{} generates $\mathrm{Si^{12+}}$ traces comparable at low energy range $0 \leq E_{\mathrm{k}} \leq 25$ with \nttwelve{} and minor improve in cutoff energy, total energy-integrated $\mathrm{Si^{9+}}$ yield from \ntgsix{} exceeds that of \ntsix{}. Nevertheless, their yield remain well above those of either of flat-foil targets (see Fig.~\ref{fig:ion spectra}).

A couple of studies \citep{McGuffey_njp_2016,Zhanna_prx_2019} have been carried out on Si based nanowires and foils. Of these two studies, Ref. \citep{McGuffey_njp_2016} reported $\mathrm{Si}^{11+}$ reaching $0.8~\mathrm{MeV}$ per nucleon energy generated from thin $\mathrm{Si_3N_4}$ foils irradiated by $40~\mathrm{fs}$ pulses at $3\times10^{20}~\mathrm{W/cm^2}$. In the present experiment, the \ntsix{} target produces $\mathrm{Si}^{9+}$ and $\mathrm{Si}^{12+}$ ions with cutoff energies of $44.6~\mathrm{MeV}$ and $74.4~\mathrm{MeV}$, corresponding to approximately $1.6$ and $2.7~\mathrm{MeV}$ per nucleon, respectively. These energies exceed the reported $\mathrm{Si}^{11+}$, although the experiments differ in charge state, laser intensity, and target configuration.

\subsection{Polarization-rotation control as clearest signature of DLA electrons}

The interaction of laser with rotated grating (NTRG) targets provides a more stringent test of the DLA picture. Rotating the same target by $90^\circ$ in the target plane changes only the relative orientation of the laser polarization and the trench long axis, while all the other target parameters are kept fixed. Figure \ref{fig:ion spectra} shows that, for both the \ntrgsix{} (see red dash line in Fig.\ref{fig:ion spectra}) and NTRG$_\mathrm{12}$ (see blue dash line in Fig.\ref{fig:ion spectra}) targets, the spectra lie an order of magnitude or more below NTG$_\mathrm{6}$ and \ntgtwelve{} spectra, respectively and are essentially indistinguishable from the \sionsilica flat-foil baseline for both protons (see Fig. \ref{fig:ion spectra}(a)) and $\mathrm{Ci}^{6+}$ (see Fig. \ref{fig:ion spectra}(b)). This is the clearest experimental signature of a \textit{polarization-controlled} DLA mechanism. When the laser electric field is aligned with the trench long axis, the periodic geometry behaves like a flat-foil, and the structured-target enhancement vanishes. The result is consistent with the DLA picture discussed earlier for the pillars and rules out interpretations in which the enhancement arises solely from an increased surface area or from a geometric match independent of polarization. These results suggest that the enhancement observed for the pillar and grating targets when the laser polarization is perpendicular to the trench axis arises from a similar mechanism. The rotated gratings thus provide a control for examining the role of laser polarization.

\subsection{The advantage of the thin air-bridged $\mathrm{SiO_2}$ substrate}

As discussed earlier, a thin substrate plays a critical role in limiting the broadening of the hot electrons flux via collisional and resistive transport \cite{Zhuo_pop_2013, Geng_mre_2020}, reducing energetic electron populations at the rear surface and subsequently the peak sheath amplitude. The $1~\micron$ $\mathrm{SiO_2}$ substrate used in this work allows energetic electrons to reach the rear surface on a much shorter timescale than the ion response time scale and while maintaining mechanical stability for the duration of the laser-target interaction. A thicker substrate would increase the electron transport time scale, therby reducing the overall efficiency. 

A small but consistent difference is observed between \silica{} and \sionsilica{} flat-foil targets used as the geometry-matched reference for the structured targets. The \silica{} produces somewhat higher light- and heavy-ion yields (see solid black line in Fig.\ref{fig:ion spectra}) compare to \sionsilica{} target (see solid gray line in Fig.\ref{fig:ion spectra}), which can be attributed to the drawbacks of having additional $2\mathrm{\mu m}$ crystalline Si layer acting as an additional charge-transport medium between the hot electrons and the rear-side sheath field \cite{McGuffey_njp_2016}. The difference is small compared with the pillar and grating enhancements, but it is worth noting because the \sionsilica{} target is the appropriate electron-supply control for the air-bridged structured targets, while the bare \silica{} foil isolates the effects of the substrate alone.

\subsection{Mitigation of contaminant screening at high electron flux} 

A long-standing limitation of TNSA from realistic targets is the screening of the accelerating field by contaminant species \cite{Petrov_pop_2010}, which is often observed to be a hydro-carbon layer. The contaminants supply common ions, i.e., protons and $\mathrm{C^{6+}}$ with $Z/A\geq1/2$. These species respond earliest in the time-ordered acceleration sequence. Once mobilized, they partially neutralize the sheath and reduce the maximum energy attainable by the heavier species \cite{Petrov_pop_2010}. In flat-foil experiments, this limitation is usually mitigated either by resistive preheating \cite{Hegelich_prl_2002} of the target or by the controlled replacement or coating of the rear surface. These approaches are not easily compatible with lithographically engineered nanostructures.

NEU-TNSA relies on an alternative mechanism. The hot-electron flux generated by the NT$_\mathrm{6}$ is sufficiently intense that most of the contaminants are promptly depleted, and after the depletion the sheath field remains strong enough to both ionize heavy ions to high charge, and accelerate heavier ions, such as $\mathrm{Si^{12+}}$, $\mathrm{C^{6+}}$ or $\mathrm{O^{6+}}$ observed in our experiments, to multi-MeV energies. In this regime, the contaminants do not simply suppress heavy-ion acceleration but instead constitute its first stage. Their rapid depletion clears a low-density channel through which the residual sheath field can act on the heavier species behind them. The enhanced proton spectrum in Fig. \ref{fig:ion spectra}(a) is the diagnostic signature of this first stage, while the simultaneous enhancement of $\mathrm{Si^{12+}}$, $\mathrm{O^{6+}}$,  and $\mathrm{Si^{9+}}$ in Figs \ref{fig:ion spectra}(c-e) reflects the persistence of a strong field after the lighter species have been expelled. This interpretation is consistent with the observed scaling of the heavy-ion enhancement with $Z$, because both $T_e$ and the sheath duration following contaminant depletion are greater in the structured-target case.

\subsection{Experimental performance compared to simulation}
We found good qualitative agreement between the experimental results and the 3D PIC simulations discussed in section \ref{PIC}. As predicted by the simulations, the \ntsix{} target outperforms the other target configurations. Some quantitative differences remain between the simulations and experiment, mainly because the simulations use idealized laser profile. The simulations assume a $\mathrm{CH_2}$ contaminant layer with a fixed thickness and a diffraction-limited laser focal spot perfectly centered on the target. These conditions are not fully reproducible in the experiment. The actual contaminant layer may vary from shot to shot, may contain additional species, and may be thicker or thinner than the simulated layer due to exposure of the targets to ambient atmosphere before vacuum pumping.

The measured focal spot during the experimental campaign is elliptical, with a major-to-minor axis ratio of $\approx 2.1$ (see Appendix~\ref{app:aleph_laser}), with the major axis along the polarization direction. This differs from the diffraction-limited focal spot used in the simulations and can reduce the peak intensity and the resulting hot-electron temperature, $T_e$. In addition, a small misalignment between the laser-polarization direction and the trench geometry can reduce the efficiency of DLA compared with the perfectly aligned simulation geometry. The experiment also shows energetic $\mathrm{Si}^{9+}$ ions that attain very small kinetic energy in our simulations. It may be because depending on the strength of the sheath field, much of the $\mathrm{Si}^{9+}$ is ionized to $\mathrm{Si}^{12+}$, which may not be the case in the experiment. Despite these differences, the species-dependent and geometry-dependent trends predicted by the simulations agree well with the measurements, supporting the physical mechanism and trend considered in the simulations.

\subsection{Limitations and uncertainties}
Several systematic uncertainties qualify the present interpretation. The image-plate response saturates at the high end of the proton population, limiting absolute proton-flux measurements above the saturation threshold of the BAS-TR scanner used here (see Appendix \ref{app:data}). The cutoff energies themselves are unaffected, but the integrated proton number above the saturation threshold should be treated as a lower limit. In regions where heavy-ion parabolas overlap with neighboring charge states, the lineout-based species identification shown in Figure \ref{fig:TPS} becomes less reliable. Shot-to-shot variability in the contaminant column, although mitigated by the high contrast of the laser pulse, remains the dominant source of scatter in the heavy-ion cutoff energies. The spectra reported in Figure \ref{fig:ion spectra} are averaged over multiple shots to suppress this effect, but a residual variability of approximately $10$-$20 \%$ persists at the highest energies. Finally, no direct measurement of the hot-electron spectrum was available during this campaign. Therefore, the conclusions regarding $T_e$ are inferred from the ion data and PIC simulations rather than measured independently. A future campaign will address this limitation by deploying an electron spectrometer in the laser-forward direction and a backward-looking TPS to capture the front-surface ion population that escapes the present setup. These diagnostics will separate the front- and rear-side contributions to the measured spectra and provide an independent constraint on $T_e$. 

\section{Conclusion} \label{sec:summary}
We have experimentally demonstrated enhanced ion acceleration from periodic Si nanosturctures supported by thin, air-bridged SiO$_2$ foils. For the laser parameters tested, the 0.6 \micron{} pillars give the highest cutoff energies and largest integrated yields for most of the identified ion species. To the best of our knowledge, this is the highest energy reported in Si charge-state spectra from a planar or microstructured target of this kind.  

The optimum of energy and yield spectra generated using pillars with 0.6 \micron{} trench width is limited to present laser parameters and increasing the laser intensity, may result in pillars with 1.2 \micron{} trench width dominating the spectra. Additional diagnostics, including electron spectrometer and a backward-looking TPS, could help distinguish electron heating and ion-acceleration mechanisms for different front-surface geometries in future campaigns.

\begin{acknowledgments}
This work is supported by US National Science Foundation grant no.  PHY-2109087.  The ALEPH experiments at Colorado State University were supported through the LaserNetUS initiative by the U.S. Department of Energy, Office of Science, Fusion Energy Sciences, under Award No.~DE-SC0021246. Part of this work was performed at the Cornell NanoScale Facility, a member of the National Nanotechnology Coordinated Infrastructure (NNCI),  supported by the National Science Foundation under Grant NNCI-1542081.  RSR and GS would like to thank Texas Advanced Computing Center (TACC) for providing HPC resources.  JJR acknowledges support from Vannevar Bush Fellowship ONR award N000142012842.
\end{acknowledgments}

\bibliography{NEU_TNSA}

\appendix

\section{Setup, Data Acquisition and Processing} \label{app:data}

The experimental setup is fully described in Appendix B. A laser beam with a wavelength of $400 \mathrm{nm}$, obtained by frequency doubling the $800 \mathrm{nm}$ fundamental beam of a Ti:Sa laser system \citep{Wang_OL_2017}, interacts with a solid target consisting of an $\mathrm{SiO_2}$ nanostructure array on a wafer and produces an ion beam that is accelerated mainly along the target-normal direction from the rear side of the wafer. The ions are detected using a Thomson Parabola Spectrometer (TPS) located in a secondary vacuum chamber. This arrangement allows the shot rate to be limited only by the pumping and venting cycles of this small chamber, which is maintained at the $\sim 10^{-5} \mathrm{mbar}$ pressure level required for the safe operation of the TPS high-voltage electrodes. After passing through combined electric and magnetic fields, which disperse the ions according to their charge-to-mass ratios and energies, the resulting parabolic ion traces are recorded on an image plate. This configuration allows the simultaneous identification of ion species such as Si, O, C, and protons, as well as the measurement of their cutoff energies for a wide range of silicon-based nanostructured target geometries.

\begin{figure}
\centering
\includegraphics[width=1 \linewidth]{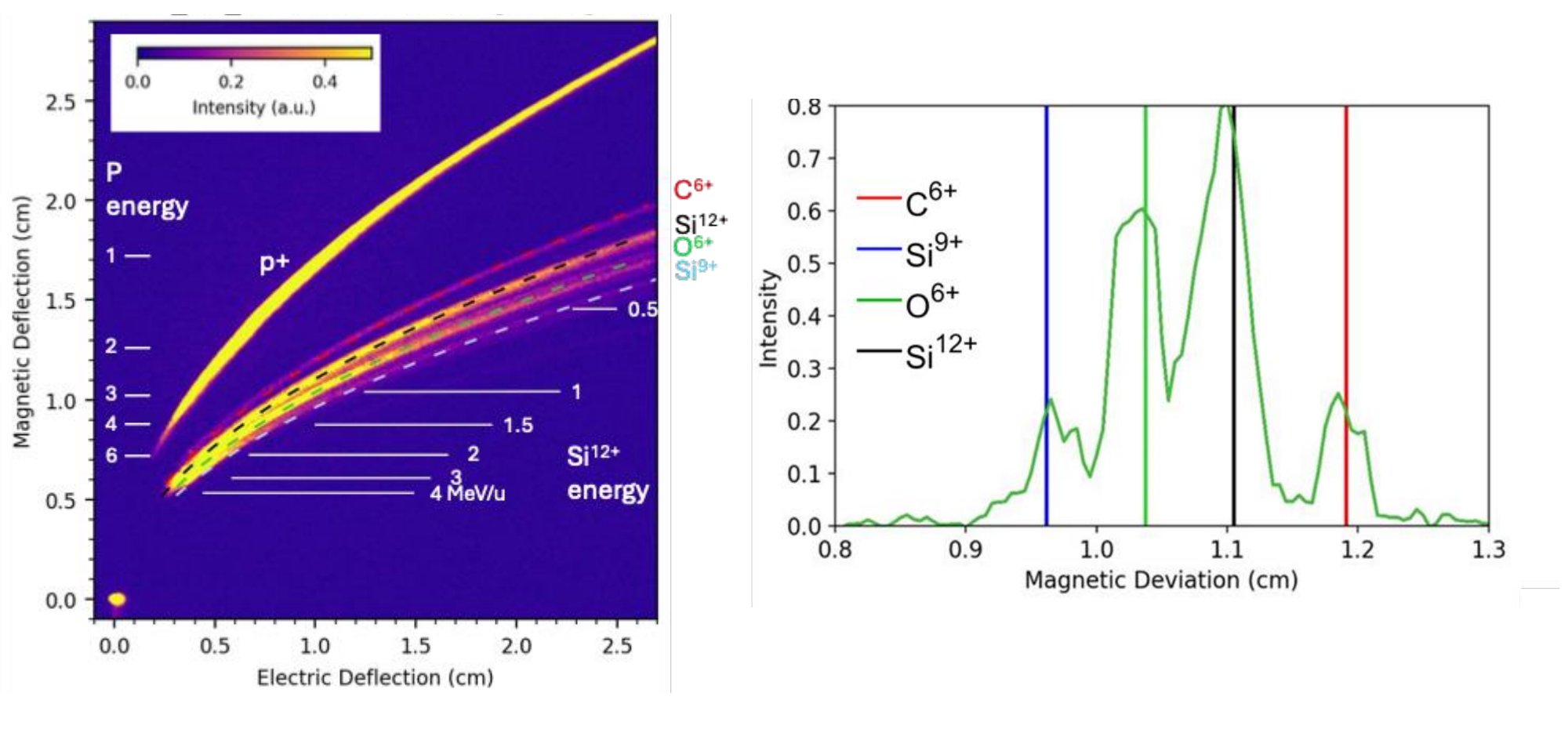}
\caption{Thomson parabola spectrometer (TPS) image (left) and the corresponding intensity lineout as a function of magnetic deviation, extracted at an electric deviation of $1~\mathrm{cm}$ (right). The distinct peak positions associated with different charge states enable clear identification of the ion species and quantitative comparison of their relative yields.}
\end{figure}

The raw image-plate scans \cite{Martin_RSI_2022} were first cropped to isolate the region of interest, rotated to align the spectrometer axes, and processed to remove edge artifacts. A background signal was estimated from a user-defined region adjacent to the ion traces and subtracted from the full image to suppress contributions from plate nonuniformity and stray light. The resulting deflection map was then converted into electric- and magnetic-deflection coordinates, enabling direct comparison with simulated ion trajectories. Four aluminum foils with thicknesses of $7$, $14$, $25$, and $45 \, \mathrm{\mu m}$, inserted at the TPS entrance, provided absolute energy reference points that validated the deflection-to-energy mapping over the proton calibration range (Appendix \ref{app:ip_calibration}).

Ion species were identified by comparing the measured parabolic deflection traces with calculated trajectories for candidate charge-to-mass ratios under the known electric and magnetic field strengths of the TPS (Figure 3(a)). Proton tracks served as a reference because of their strong signal and well-defined curvature. Heavier ions, such as Si, O, and C, were distinguished by their systematically lower magnetic deflections and the characteristic separation between adjacent charge states. The simulated ion trajectories were calculated using a facility-provided trace-analysis script. Species identification was also performed using vertical lineouts extracted at fixed electric-deflection values. For an electric deflection of $1 \, \mathrm{cm}$, as shown in Figure 3, the resulting magnetic-deflection profiles exhibit distinct peaks at the expected positions of protons, $\mathrm{C^{6+}}$, $\mathrm{O^{6+}}$, $\mathrm{Si^{9+}}$, and $\mathrm{Si^{12+}}$, enabling unambiguous identification of each charge state. The relative peak amplitudes reflect the species-dependent ion production and form the basis for reconstructing the energy-resolved spectra. This lineout-based approach is particularly effective in regions where the parabolic traces partially overlap, allowing reliable discrimination even between closely spaced heavy-ion charge states. Overlaying the corresponding simulated curves on the measured image also enabled energy calibration, cutoff-energy evaluation, and extraction of the position-dependent kinetic energy for each species.

\section{Target design and fabrication} \label{app:fabrication}
\begin{figure*} \label{figapp:appendixB}
\centering
\includegraphics[width=1 \textwidth]{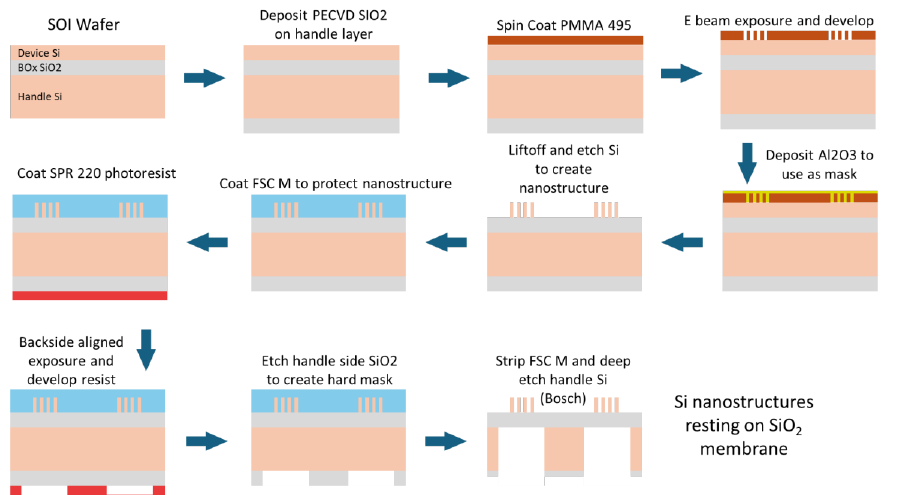}
\caption{Fabrication flow for Si nanostructures atop air-bridged micron-thick SiO$_2$ substrates. The robustness of such structures has been tested by us in previous experiments}
\end{figure*}

The air-bridged targets were fabricated at the Cornell NanoScale Facility using commercially available 100 mm diameter buried-oxide silicon-on-insulator wafers. The wafers consisted of a 2 $\mu$m crystalline Si device layer, a 1 $\mu$m buried SiO$_2$ layer, and a Si handle wafer. As illustrated in Fig.  \ref{figapp:appendixB}, 3 $\mu$m PECVD SiO$_2$ film was first deposited on the handle side and used as a hard mask. On the device side, a 200 nm layer of PMMA 495 A4 electron-beam resist was spin-coated and patterned using a JEOL 6300 electron-beam lithography system. A 70 nm Al$_2$O$_3$ layer was then evaporated onto the patterned resist and subsequently lifted off in acetone, forming a hard mask on the Si device layer.

The 2 $\mu$m Si device layer was etched using a Unaxis 770 system with a modified Bosch process containing a higher proportion of C$_4$F$_8$ to obtain an anisotropic Si etch. This process produced approximately $100~\mu\mathrm{m} \times 100~\mu\mathrm{m}$ nanostructured target arrays separated by 1 cm. After fabrication of the nanostructures, a layer of FSC M was spin-coated on the device side to protect the structures during subsequent processing of the handle layer.

For processing of the handle side, a 3 $\mu$m layer of SPR 220 3.0 photoresist was spin-coated on the PECVD SiO$_2$ layer. The backside mask was aligned with the nanostructured arrays on the device side using a SUSS MA6 mask aligner equipped with cameras beneath the wafer. After exposure and development of the resist, the PECVD SiO$_2$ layer was etched using an Oxford 80 system with a CHF$_3$/O$_2$ reactive-ion-etching recipe, producing a hard mask for the subsequent handle-layer etch.

\begin{figure}
\centering
\includegraphics[width=1 \linewidth]{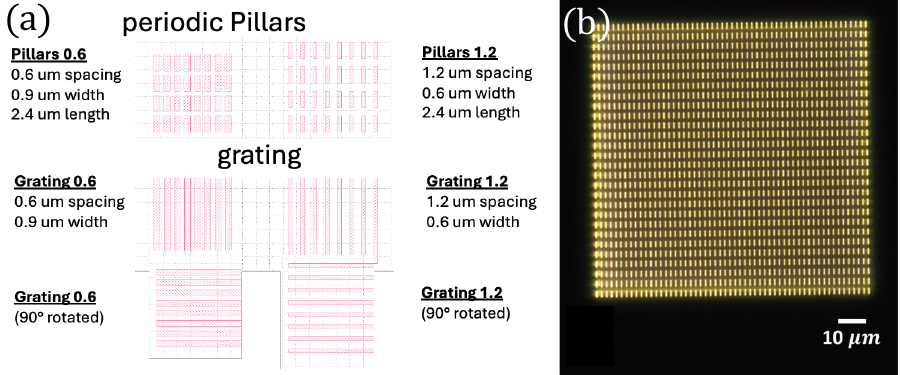}
\caption{Different layouts of the periodic nanostructures tested in the 2025 experimental campaign. (a) Schematic representations of the different periodic nanostructure configurations. (b) $50\times$ dark-field optical micrograph of a $100~\mu\mathrm{m}\times100~\mu\mathrm{m}$ pillar array with a $1.2~\mu\mathrm{m}$ trench spacing, fabricated on an air-bridged $\mathrm{SiO_2}$ substrate.}
\end{figure}

The wafer was then placed in a resist-strip bath to remove the SPR 220 and FSC M layers. Any remaining Al$_2$O$_3$ hard mask was removed using an Al etchant. Finally, the Si handle layer was completely etched in the Unaxis 770 using a standard Bosch deep-Si-etching process. The buried SiO$_2$ layer acted as an etch stop during both the device- and handle-layer etching steps and remained as the air-bridged substrate supporting the nanostructured targets.

\section{ALEPH Laser Parameters and Focal-Spot Characterization}
\label{app:aleph_laser}

The experimental campaign was carried out at the ALEPH laser facility at Colorado State University to investigate ion acceleration from nanostructured silicon targets driven by frequency-doubled ($\lambda_{\rm L} =400~\mathrm{nm}$) laser pulses. Frequency doubling was used to suppress the prepulse pedestal of the fundamental, which is important for preserving the engineered nanostructure on the front surface of the target up to the arrival of the main pulse. The on-target beam was focused using an $f/2$ off-axis parabolic (OAP) mirror placed inside the interaction chamber. This appendix summarizes the laser performance during the campaign, including the pulse energy at $\lambda_{\rm L} = 800~\mathrm{nm}$ and the $\lambda_{\rm L} =400~\mathrm{nm}$ energy delivered on target, the compressed pulse duration~\cite{Wang_OL_2017} , and the focal-spot characterization.

On every shot, the energy delivered on target after transport and focusing losses was monitored. Because the multi-joule level beam would damage the energy meters, the pulse energy measured thought a calibrated leak through one of the beam transport mirrors. 
The on-target energy corresponds to the calibrated joule-level energy delivered into the target chamber, with the attenuation factor and transport/focusing losses already included. The campaign-averaged mean energies, $1\sigma$ shot-to-shot standard deviations, and relative fluctuations are summarized in Table~\ref{table:laser_energy}.

\begin{table}[htbp]
\centering
\caption{Campaign-averaged laser energies and shot-to-shot fluctuations measured during the ALEPH experimental campaign.}
\label{table:laser_energy}
\begin{tabular}{lccc}
\hline
Stage & Mean & $\sigma$ & Relative fluctuation \\
\hline
$800~\mathrm{nm}$ (fundamental, $1\omega$) & $22.61~\mathrm{J}$ & $0.91~\mathrm{J}$ & $4.0\%$ \\
$400~\mathrm{nm}$ ($2\omega$), on target & $4.27~\mathrm{J}$ & $0.21~\mathrm{J}$ & $4.9\%$ \\
\hline
\end{tabular}
\end{table}

The relative shot-to-shot energy fluctuation remained below $5\%$, indicating reproducible laser operation throughout the campaign. The compressed pulse duration was extracted from the full width at half maximum (FWHM) of the reconstructed temporal intensity profile~\citep{Wang_OL_2017} by linear interpolation between adjacent samples, giving
\begin{equation}
\tau_{\mathrm{FWHM}} = 41.2 \pm 0.4~\mathrm{fs}.
\end{equation}
The quoted uncertainty reflects the interpolation step and does not include systematic uncertainties associated with the temporal-characterization diagnostic.

The focal spot at best focus was imaged onto a calibrated camera through a high-magnification microscope objective. The measured intensity distribution was elliptical, with FWHM widths of $2.3~\mu\mathrm{m}$ along the laser-polarization direction and $1.1~\mu\mathrm{m}$ transverse to it, corresponding to an aspect ratio of approximately $2.1$. For an $f/2$ OAP, the diffraction-limited Airy FWHM scales approximately as
\begin{equation}
d_{\mathrm{FWHM}} \simeq 1.03\,\lambda N,
\end{equation}
where $N$ is the $f$-number of the OAP. This gives diffraction-limited FWHM values of approximately $1.65~\mu\mathrm{m}$ at $800~\mathrm{nm}$ and $0.82~\mu\mathrm{m}$ at $400~\mathrm{nm}$.

The focal-spot characterization was performed at the operating wavelength of $400~\mathrm{nm}$. At this wavelength, the measured minor axis of $1.1~\mu\mathrm{m}$ is approximately $1.3$ times the diffraction-limited value, whereas the major axis of $2.3~\mu\mathrm{m}$ is approximately $2.8$ times the diffraction limit. The elongation along the laser-polarization direction is attributed to residual astigmatism and small alignment imperfections in the focusing optics.

To increase the experimental shot rate and maintain a chamber vacuum of approximately $10^{-5}~\mathrm{bar}$, the Thomson parabola spectrometer (TPS) and its image-plate detector were positioned in an adjacent vacuum chamber connected to the primary interaction chamber. The TPS employed orthogonal electric and magnetic fields to spatially separate ions according to their charge-to-mass ratio, enabling species-resolved detection. Image plates were used as the primary detector because of their high spatial resolution and ability to simultaneously record multiple ion species, including protons, carbon, oxygen, and different silicon charge states.

\section{Image-Plate Energy Calibration Using Proton Traces and Validation of the Analysis Code}
\label{app:ip_calibration}

This appendix describes the absolute energy-axis calibration of the image-plate detectors used in the Thomson parabola spectrometer and the validation of the first-principle analysis code used to map raw image-plate (IP) coordinates onto proton kinetic energy. The method uses the well-characterized stopping power of protons in aluminum. By placing Al foils of known thickness in front of the IP, sharp intensity cutoffs appear along the recorded proton traces at deflections corresponding to the proton range in each foil. These cutoff points provide absolute position-energy calibration anchors against which the analytical spectrometer model is benchmarked.

\begin{figure}
\centering
\includegraphics[width=1 \linewidth]{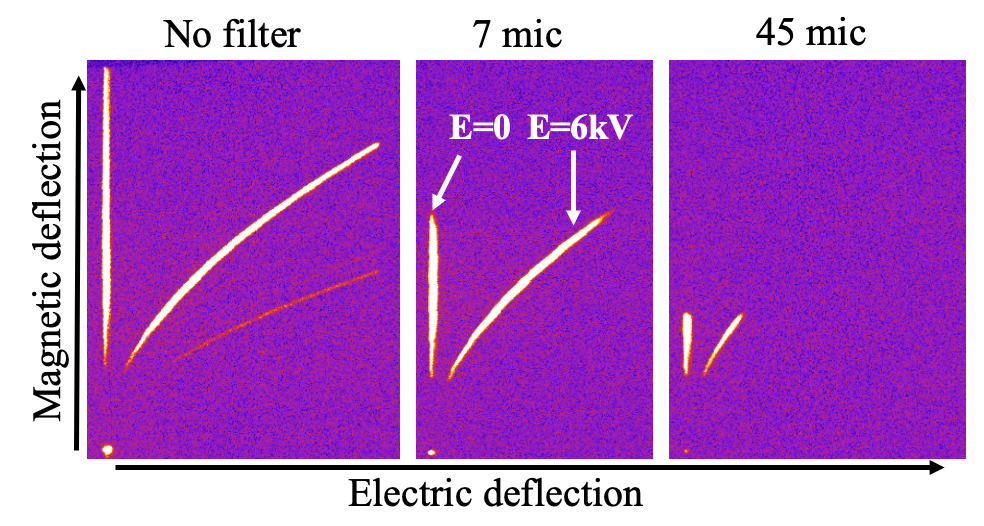}
\caption{Raw Thomson parabola spectrometer (TPS) image-plate traces for three Al-filter conditions (left to right): no filter, $7~\mu\mathrm{m}$, and $45~\mu\mathrm{m}$. Each panel is a superposition of several consecutive shots recorded for two electric-field conditions: magnet-only shots with the electric field turned off ($E=0$), producing the near-vertical streak, and shots with an applied TPS voltage of $6~\mathrm{kV}$, producing the parabolic ion traces, as indicated in the center panel. The bright zero-order spot at the bottom of each panel, produced by undeflected neutral particles and X-rays, provides the no-deflection reference. The low-energy end of the proton parabola becomes progressively shorter as the Al-filter thickness increases. In the no-filter case (left panel), a faint Al-ion trace is also visible along a flatter parabola than the dominant proton trace.}
\end{figure}

The TPS applies electric ($E$) and magnetic ($B$) fields transverse to the ion-propagation direction. For a nonrelativistic ion of charge $q$, mass $m$, and kinetic energy $E_k$, the electric and magnetic deflections scale as
\begin{equation}
y \propto \frac{q B L_B}{\sqrt{2mE_k}},
\qquad
x \propto \frac{q E L_E}{2E_k},
\end{equation}
where $L_B$ and $L_E$ are the effective magnetic- and electric-field lengths, respectively, and the proportionality constants include the drift distance from the field region to the IP.

Eliminating $E_k$ gives
\begin{equation}
y^2 \propto \frac{q}{m}x,
\end{equation}
so that each ion species, characterized by a particular value of $q/m$, follows a distinct parabola in the $(x,y)$ plane. Lower-energy ions are deflected farther along the parabola because their longer transit time through the electric and magnetic fields produces a larger net deflection.

Calibration shots were performed using $7~\mu\mathrm{m}$-thick flat aluminum foil targets irradiated by the main laser pulse, producing a broadband proton spectrum dominated by target-normal sheath acceleration (TNSA). Four Al filters with thicknesses of $7$, $14$, $25$, and $45~\mu\mathrm{m}$ were inserted into the TPS entrance such that they intercepted the proton beam upstream of the IP.

A proton reaches the IP only when its kinetic energy exceeds the cutoff energy,
\begin{equation}
E_{\mathrm{cut}}(t_{\mathrm{Al}}),
\end{equation}
defined as the energy for which the proton range in aluminum is equal to the filter thickness $t_{\mathrm{Al}}$. Protons with lower energies are stopped inside the filter and therefore do not reach the detector. Because the position along the proton parabola is a monotonic function of energy, this threshold appears on the recorded trace as a sharp intensity edge at the deflection corresponding to $E_{\mathrm{cut}}$.

Increasing the Al-filter thickness shifts $E_{\mathrm{cut}}$ to higher energies and progressively truncates the low-energy, high-deflection portion of the proton trace closer to the TPS origin, as illustrated in Fig.~8. The values of $E_{\mathrm{cut}}(t_{\mathrm{Al}})$ for the four filters were obtained from proton stopping-range calculations using NIST PSTAR/SRIM and were used as absolute energy references for the calibration~\citep{Martin_RSI_2022}

For each filter, an intensity profile was extracted along the proton parabola from the scanned IP. The cutoff position was defined as the midpoint of the falling intensity edge, corresponding to the $50\%$ intensity level. This criterion reduces sensitivity to the IP background and finite spatial resolution. The procedure therefore provides four absolute calibration points of the form
\begin{equation}
\left(x_{\mathrm{cut}},\,y_{\mathrm{cut}},\,E_{\mathrm{cut}}\right).
\end{equation}

The analytical proton parabolic traces were calculated using facility provided script from the measured electric and magnetic field strengths, effective field lengths, and drift distance between the field region and the IP. The calculated parabola was then overlaid on the calibration IP scan, as shown by the red solid curve in Fig.  9 . The four experimentally determined cutoff positions, shown by the black error-bar markers, fall on the theoretical proton curve over the calibrated energy range of approximately $0.45$-$20~\mathrm{MeV}$.

\begin{figure}
\centering
\includegraphics[width=1 \linewidth]{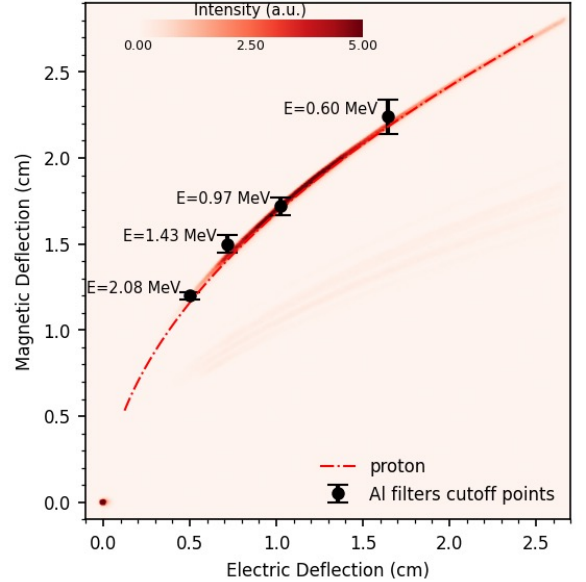}
\caption{Energy calibration of the Thomson parabola spectrometer (TPS) coupled to an image-plate recording system using proton traces and Al-filter cutoff points. The background image corresponds to ions produced from a $7~\mu\mathrm{m}$ Al foil target with no filter placed at the TPS entrance. Overlaid on the image are the analytical proton trajectory calculated from the spectrometer model (red dashed curve) and four experimentally determined cutoff points (black markers) obtained from companion shots with $7$, $14$, $25$, and $45~\mu\mathrm{m}$ Al filters inserted at the TPS entrance. The markers are labelled with their corresponding proton cutoff energies. The bright zero-order spot at the origin, produced by undeflected neutral particles and X-rays, defines the $(0,0)$ reference. The agreement between the four experimental calibration points and the analytical proton trajectory validates the deflection-to-energy mapping used in the spectral analysis.}
\end{figure}

The agreement between the experimental cutoff positions and the analytical proton trace validates the field and geometry parameters used in the spectrometer model, together with the $(x,y)\rightarrow E_k$ inversion over the calibrated $0.45$-$20~\mathrm{MeV}$ energy interval. After validation using the calibration shots, the same analysis procedure was applied to the experimental campaign shots to convert the raw IP traces into kinetic-energy spectra for the different ion species.


Image plates (Fujifilm BAS-TR) were scanned on a GE Storm 820 in storage-phosphor mode at normal sensitivity (PMT 704 V), with 635 nm excitation and a 390 nm band-pass emission filter, at 50 \micron{} pixel size. Scanner counts were converted to PSL per pixel using the absolute response of this scanner as determined at the CSU Advanced Beam Laboratory with a 55Fe source. The measured signal was then renormalized to a fixed delay of 30 minutes after exposure by the factor F(30)/F(t), where t is the measured scan delay for each plate (5, 10 or 20 minutes) and F is the biexponential fading response F(t) = 0.162 + 0.436 exp(−t/18.9) + 0.403 exp(−t/1641.5), with t in minutes. The resulting factors are 0.720, 0.789 and 0.909 for t = 5, 10 and 20 minutes. This PSL30 is the quantity used as input to the published BAS-TR response functions for protons and carbon; for the species with no available calibration, yields are quoted directly in PSL30/MeV/sr/shot.

Finally, the processed signal was normalized either per energy bin or per unit solid angle to obtain quantitative proton and heavy-ion spectra suitable for comparison between different experimental shots.

\paragraph{Operational note.}
Shots on silicon targets produced substantially more debris than the Al calibration shots. To preserve the laser focal-spot quality during the campaign, the disposable protective optic in front of the off-axis parabolic mirror was replaced after approximately every $20$-$25$ Si-target shots.

\section{3D Particle-in-cell Simulation} \label{app:PIC}

The laser-target interaction was simulated using the 3D PIC code WarpX \cite{WarpX}. The simulation box has transverse dimensions $L_y = L_z = 4.25~\micron$ and extends from $y_{\min} = -L_y/2$ to $y_{\max} = L_y/2$, with the same extent in the $z$ direction. The longitudinal dimension is $L_x = 18~\micron$, extending from $x = -1~\micron$ to $x = 21~\micron$. The grid spacings are $\Delta y = \Delta z = 22~\mathrm{nm}$ in the transverse directions and $\Delta x = 21.5~\mathrm{nm}$ in the laser-propagation direction. The time step is $\Delta t \approx 0.022~\mathrm{fs}$. We use 64 particles per cell for each species representing the initially neutral Si target and 27 particles per cell for each species representing the initially neutral $\mathrm{SiO_2}$ substrate. The target is positioned at $x = 5~\micron$, and the linearly polarized laser is focused onto the target surface. Only ADK ionization is used to ionize the target. The laser parameters are $\tau_L = 45~\mathrm{fs}$, $\lambda_L = 400~\mathrm{nm}$, $I_L \approx 10^{21}~\mathrm{W/cm^2}$, and $P_L \approx 80~\mathrm{TW}$, corresponding to a normalized laser vector potential of $a_0 \approx 10$.

The initial mass densities of Si, $\mathrm{SiO_2}$, and the $\mathrm{CH_2}$ contaminant layer are taken to be $\rho_{\mathrm{Si},0} = 2.33~\mathrm{g/cm^3}$, $\rho_{\mathrm{SiO_2},0} = 2.20~\mathrm{g/cm^3}$, and $\rho_{\mathrm{CH_2},0} = 1~\mathrm{g/cm^3}$, respectively. The $10~\mathrm{nm}$ contaminant layer cannot be spatially resolved at the current simulation resolution. Its density is therefore reduced by a factor of 10, while its thickness is increased by the same factor to preserve its areal density. Our high-resolution 2D simulations confirm that this rescaling has no effect on the ion spectra.

\end{document}